# FreeWaySim: A Macroscopic Simulation Tool for Both First- and Second-Order Traffic Flow Modeling

**Nazmul Haque, PhD**

Assistant Professor

Accident Research Institute (ARI)

Bangladesh University of Engineering and Technology (BUET), Dhaka

Email: nhaque@ari.buet.ac.bd

# Abstract

Macroscopic traffic flow models are the usual basis for evaluating freeway management strategies and the first order Cell Transmission Model (CTM) and the second order METANET are the two most widely used. The existing software, however, will only run one model at a time so to compare them you need to have separate descriptions of the same freeway. This paper presents FreeWaySim, a Python tool with a GUI which allows one freeway description to be run with either model. Ramp controllers, incidents, performance measures, diagnostics, field data comparison and automatic METANET calibration are all shared. The CTM reproduces the CTMSIM to machine precision. METANET uses the standard formulation with the merging, lane drop and speed limit terms and matches an independent implementation to about 10^-15. All 30 of the benchmark checks against traffic flow theory pass. On a hypothetical 10 mile corridor with a lane drop and nine ramps, identical inputs led to materially different results. METANET predicted 21% less delay, a 26% reduction in evening peak travel time, shorter queues and a 6% capacity drop which the CTM is unable to reproduce. The models agreed on the direction of the ramp metering and incident effects but the magnitudes differed by a factor of three to four. A single parameter change could move METANET's delay from -41% to +143%, a range wider than the gap between the two models. Calibration therefore matters far more than model choice and having a shared tool makes the model dependence visible before it ever gets to the point of making a decision.

# 1. Introduction

Traffic simulation lets engineers test changes to a road network before committing to them. A dynamic model fed with initial and boundary conditions, control inputs and exogenous variables reproduces the evolution of the traffic state over time. Implemented in a computer, it becomes a cost-effective tool for planning new or extended infrastructure, developing and evaluating control strategies, short-term prediction, and assessing incidents, road works or demand growth (Papageorgiou et al., 2010).

The alternative, field trials and before-and-after assessments, is expensive and can examine only a few alternatives. Such trials also overlook a scheme's wider effects on the network (Hall et al., 1980). Simulation fills this gap by letting many alternatives be compared under identical conditions.

Three levels of detail are in use. Microscopic models describe the longitudinal (car-following) and lateral (lane-changing) movement of individual vehicles, whereas macroscopic models treat traffic as a fluid described by aggregate density, mean speed and flow (Papageorgiou et al., 2010). Mesoscopic models sit between the two: DYNASMART, for example, moves vehicles individually or in packets but advances them with macroscopic flow relationships (Mahmassani, 1998).

Each level has its role. Microscopic models dominate the simulation market and represent driver messages, mixed automated and conventional traffic, or detailed layout changes most directly (Papageorgiou et al., 2010). Their many physical and behavioural parameters, however, are hard to observe, calibrate and validate, and the computing effort is high (Hossain et al., 2016; Wu et al., 2022). Mesoscopic models suit dynamic traffic assignment, where individual itineraries and route choice must be tracked across a network (Mahmassani, 1998).

Macroscopic models are needed when the network is large, answers are needed quickly, or the model is embedded in estimation and control. Their computing effort is far lower and does not grow with the number of vehicles, their data requirements are modest, and their analytic form admits Kalman filtering, feedback control and gradient-based optimization (Papageorgiou et al., 2010; Hossain et al., 2016). They are also deterministic: one run per scenario suffices, and the analyst's attention moves to the robustness of results to demand and parameters. These properties make them the usual basis for ramp metering,

Macroscopic models are classed as first- or second-order (Zhao et al., 2025). First-order models combine the conservation equation with a static speed–density relationship; second-order models add an independent dynamic equation for speed (Kays et al., 2015).

The first-order family descends from the LWR model (Lighthill and Whitham, 1955; Richards, 1956). Daganzo's (1994) Cell Transmission Model (CTM) is a Godunov discretization of it, an approach prepared by Lebacque (1996), and was extended to networks by Daganzo (1995a). First-order models assume that speed follows density instantaneously, which implies unbounded acceleration (Zhao et al., 2025). They therefore cannot reproduce traffic instability, delayed driver response or anticipation (Hossain et al., 2016).

Second-order models add a speed equation to capture non-equilibrium states such as acceleration and inertia (Zhao et al., 2025). Payne's (1971) model is the prototype, with mean speed driven by relaxation, convection and anticipation (Hossain et al., 2016). METANET is a discrete version of Payne's model, extended to on-ramps, off-ramps and lane drops (Papageorgiou et al., 1989; Messmer and Papageorgiou, 1990).

Comparisons with real data have generally favoured second-order models (Cremer and Papageorgiou, 1981; Michalopoulos et al., 1992; Spiliopoulou et al., 2014). The price is more parameters to calibrate, simulated speeds that can leave the physical range (Zhao et al., 2025), sensitivity of calibrated models to boundary noise (Hickert et al., 2026), and a standing theoretical critique (Daganzo, 1995b). Papageorgiou (1998) concluded that the adequacy of a model should be judged by its intended use, which argues for having both classes at hand.

CTM and METANET are the two most frequently used macroscopic models, and both agree closely with field data (Hossain et al., 2016). CTM owes its popularity to analytical simplicity and to its ability to reproduce congestion-wave propagation (Hossain et al., 2016). It underpins work on ramp metering (Gomes and Horowitz, 2006), VSL control (Hadiuzzaman and Qiu, 2013) and mixed traffic with connected automated vehicles (Wu et al., 2022). METANET has been adopted by more than 100 institutions since its first version in 1989 (Papageorgiou et al., 2010). It has been validated on large networks and used for ramp metering, VSL and optimal control (Kotsialos et al., 2002a; Carlson et al., 2010b; Papamichail et al., 2010). **Table 1** summarizes the trade-offs.

**Table 1.** First- and second-order macroscopic models compared.

| Aspect | First order (CTM) | Second order (METANET) |
| --- | --- | --- |
| State per segment | Density | Density and mean speed |
| Speed | Equilibrium value from the fundamental diagram | Dynamic: relaxation, convection, anticipation |
| Parameters | Free-flow speed, capacity and jam density (or wave speed) per cell | Fundamental diagram per segment plus $\tau$, $\nu$, $\kappa$, and optionally $\delta$ and $\varphi$ |
| Strengths | Few parameters, numerically robust, queue and shock-wave propagation | Non-equilibrium effects, stop-and-go waves, speed-limit effects |
| Weaknesses | Instantaneous speed change; no capacity drop in the basic form (Kontorinaki et al., 2017) | Harder calibration; speeds can leave [0, v_free]; boundary-noise sensitivity |
| Typical uses | Ramp metering, VSL, signal control, network loading, state estimation | Network simulation, ramp metering, VSL, optimal control, state estimation |

A model reaches practice through software, and the software has lagged. Reviewing the macroscopic tools available, Kurzhanskiy (2007) found FREQ poorly documented and unable to model ramp control. NETCELL was hardly used for lack of a proper user interface, and METACOR had a primitive interface with no English documentation. METANET itself has no true graphical user interface; its input files are prepared with a text editor.

Kurzhanskiy (2007) responded with CTMSIM, an interactive CTM simulator for MATLAB. It computes the performance measures reported by the PeMS detector system, reads documented configuration files and accepts user-written ramp controllers. On the second-order side, Chan et al. (2026) noted that no open-source METANET calibration existed and released one; the open-source sym-metanet provides simulation only.

Each of these tools serves one model. Comparative studies of first- and second-order models (Kontorinaki et al., 2017; Mohammadian et al., 2021; Zhao et al., 2025) therefore build their own implementations, so differences in inputs, boundary treatment or performance measures can blur the comparison. PX-Metacor was advertised to support LWR, Payne–Whitham and ARZ models, but it had not been released at the time of Kurzhanskiy's (2007) review. A practitioner who wants to know whether a strategy's benefit depends on the chosen model has no common tool.

This study develops FreeWaySim, a Python tool with a graphical interface in which one freeway description runs with either the CTM or METANET. The contributions are:

1. **A shared modeling environment.** Cells, lanes, ramps, demand and split-ratio profiles, incidents and ramp controllers are defined once. Both models read them, and every output and performance measure is computed in the same way.
2. **Verified implementations.** The CTM reproduces the CTMSIM code (Kurzhanskiy, 2007) to machine precision. METANET follows Papageorgiou et al. (2010), adds the merging and lane-drop terms and VSL, and matches an independent Python implementation (Chan et al., 2026) to about $10^{-15}$.
3. **Analysis facilities.** These cover performance measures, bottleneck detection, run diagnostics, scenario comparison, comparison with field data, and automatic METANET calibration by the output-error method of Papageorgiou et al. (2010).
4. **A side-by-side numerical study.** Both models simulate a hypothetical 10-mile corridor with no control, with ramp metering and with an incident; METANET also simulates a VSL scheme.

*Section 2* reviews research on the CTM and METANET and the existing simulation tools. *Section 3* presents both formulations and the development of FreeWaySim, including its verification. *Section 4* describes the hypothetical corridor and the results of each model, and *Section 5* compares them. *Section 6* concludes.

# 2. Literature Review

## 2.1 Research on the Cell Transmission Model

Daganzo (1994) introduced the CTM for a highway with a single entrance and exit and a trapezoidal fundamental diagram, consistent with hydrodynamic theory. Daganzo (1995a) extended it to networks and showed that it reproduces queuing and traffic dynamics well (Wu et al., 2022). Later work modelled junctions and special lanes (Daganzo et al., 1997), signalized networks (Feldman and Maher, 2002) and arterial signal optimization (Li, 2011).

Early validations were encouraging. On I-880 in California, Lin and Ahanotu (1995) found correlations of about 0.9 in free flow at a 6-s sampling interval (Hossain et al., 2016). A density-based, piecewise-linearized variant with a calibration methodology produced densities within 13% mean error on I-210 West (Muñoz et al., 2006; Hossain et al., 2016). Kurzhanskiy (2007) reproduced PeMS speed contours, VHT and VMT on a 14-mile stretch of I-210 West with CTMSIM.

Kurzhanskiy (2007) characterized the equilibria and dynamic behaviour of the asymmetric CTM and drew implications for ramp metering. The CTM has served as the plant model for optimal ramp metering (Gomes and Horowitz, 2006) and for VSL control (Hadiuzzaman and Qiu, 2013).

Researchers have extended the CTM to multiple lanes and lane changing (Carey et al., 2015), variable cell length (Canudas-de-Wit and Ferrara, 2018) and heterogeneous vehicle classes (Qian et al., 2017). Wu et al. (2022) derived fundamental diagrams for mixed connected-automated and human-driven traffic from Newell, ACC and CACC car-following models and built a mixed-traffic CTM around them. Because the basic CTM discharges queues at full capacity, first-order models with capacity drop have also been developed and validated (Kontorinaki et al., 2017).

Huang and Agarwal (2022) used the LWR model and the CTM as physics regularizers in deep learning for state estimation. With 10% of the NGSIM I-80 data, the relative error was 6.8% against 26.7% for a network without physics. The fundamental diagram is the CTM's main input, and its shape depends on traffic composition. For merging, non-lane-based heterogeneous traffic on Bangladesh's N-1 highway, Kays et al. (2015) found a third-degree polynomial speed–density relation fitted best ($R^2 = 0.912$ upstream, 0.897 in the merge).

## 2.2 Research on METANET

Papageorgiou et al. (1989) modelled the Boulevard Périphérique in Paris with a discrete Payne-type model and compared it with LWR and Payne formulations. A follow-up on a 6-km stretch reproduced speeds and volumes with standard deviations of 10.8 km/h and 714 veh/h (Papageorgiou et al., 1990; Hossain et al., 2016). Messmer and Papageorgiou (1990) released the METANET program, and Papageorgiou (1990) added destination-oriented modelling and route guidance. Papageorgiou et al. (2010) describe the mature tool and its extensions: online METANET, METANET-DTA, the optimal-control tool AMOC and the estimator RENAISSANCE.

Calibration minimizes the output error between simulated and measured flows and speeds, a practice dating to Cremer and Papageorgiou (1981). METANET has been validated on the 143-km Amsterdam network (Kotsialos et al., 2002a) and at congested off-ramps (Spiliopoulou et al., 2014). It has also been benchmarked against other continuum models (Mohammadian et al., 2021) and applied to large freeway networks with field data (Wang et al., 2022). Calibration methods include automated procedures (Ngoduy and Hoogendoorn, 2003), identification with few loop detectors (Frejo et al., 2012), the cross-entropy method (Ngoduy and Maher, 2012), and automatic differentiation with resilient backpropagation and particle swarm optimization (Poole and Kotsialos, 2016).

Two recent studies matter directly for tool design. Chan et al. (2026) released an open-source calibration that solves a nonlinear program with IPOPT and estimates ramp flows jointly from mainline data. Their mean MAPE was 0.12% on synthetic data, 26.1–30.5% on I-24 MOTION and 19.5% on PeMS I-5. Hickert et al. (2026) showed by string-stability analysis that a calibrated parameter set can amplify low-frequency boundary noise by about 4 dB (roughly 58.5% per segment); time-varying calibration tightened the resulting cost-deviation bound.

METANET is the standard plant model for freeway control (Papageorgiou and Kotsialos, 2002). Applications include coordinated and integrated optimal control in AMOC (Kotsialos et al., 2002b), VSL through speed-limit-dependent fundamental-diagram parameters (Papamichail et al., 2008), model predictive control of VSL and ramp metering (Hegyi, 2004; Carlson et al., 2010b), mainstream control (Carlson et al., 2010a), and hierarchical coordinated ramp metering (Papamichail et al., 2010). On the counter-clockwise Amsterdam A10, total time spent fell 22% with coordinated ramp metering, 47% with VSL and 49% with both (Papageorgiou et al., 2010).

METANET has been extended to incidents (Sanwal et al., 1996; Huang et al., 2025), simplified for control design (Lu et al., 2011), split into vehicle classes (Pasquale et al., 2015; Kotsialos, 2021), and reformulated to keep speeds within $[0, v_{free}]$ (Zhao et al., 2025). Against the original, Bounded-METANET reduced speed and density RMSE by 9.97% and 17.11% in a synthetic case (Zhao et al., 2025). For heterogeneous traffic in Dhaka, Hossain et al. (2016) built a stochastic Payne-type model with link-specific polynomial fundamental diagrams. METACOR joined METANET with the urban model SSMT for freeway–arterial corridors; in Paris it reproduced urban flows with deviations of 200–500 veh/h against means of 1,400–2,800 veh/h (Haj Salem et al., 1994).

## 2.3 Existing simulation tools

**Table 2** summarizes the tools reported in the attached literature. Most serve one model class, and several had usability limits that restricted their use.

**Table 2.** Macroscopic and related simulation tools.

| Tool | Traffic model | Network scope | Interface and availability, as reported | Source |
| --- | --- | --- | --- | --- |
| FREQ | First order (LWR), HCM-based | Freeway | Graphical interface; proprietary configuration files; no ramp controllers; sparse documentation | Kurzhanskiy (2007) |
| NETCELL | CTM, multicommodity | Freeway networks with three-legged junctions | Text input and output with the NETVIEW plotter; free but unsupported | Cayford et al. (1997); Kurzhanskiy (2007) |
| CTMSIM | Asymmetric CTM | One freeway with ramps | Interactive MATLAB tool; documented configuration; user-written ramp controllers | Kurzhanskiy (2007) |
| Aurora | CTM-based framework | Freeway corridors with scheduled events | Under development as CTMSIM's successor | Kurzhanskiy (2007) |
| METANET | Second order (Payne-type) | Motorway networks, with destination-oriented option | C console program; text input files; METAGRAF for graphics | Messmer and Papageorgiou (1990); Papageorgiou et al. (2010); |
| METACOR | METANET joined with SSMT | Freeway–urban corridors | Primitive interface and no English documentation | Haj Salem et al. (1994); Kurzhanskiy (2007) |
| CORFLO (FREFLO) | Payne-type freeway model | Freeway and arterial | Implementation errors never fixed; obsolete | Payne (1979); Kurzhanskiy (2007) |

| Tool | Traffic model | Network scope | Interface and availability, as reported | Source |
|---|---|---|---|---|
| | with NETFLO arterials | | | |
| DYNASMART | Mesoscopic simulation–assignment | Networks with route choice | Research tool with real-time and planning versions | Mahmassani (1998); Kurzhanskiy (2007) |
| SATURN | Simulation–assignment with cyclic flow profiles | Urban networks | Fortran; equilibrium assignment; O–D matrix updating from counts | Hall et al. (1980) |
| metanet-calibration | METANET | Freeway corridor segments | Open-source Python; calibration with Pyomo and IPOPT | Chan et al. (2026) |
| sym-metanet | METANET | Networks | Open-source Python; simulation only | Chan et al. (2026) |

None of these tools runs a first-order CTM and second-order METANET on one corridor description through a common interface. Analysts who want both must maintain two descriptions of the same freeway, two sets of inputs and two definitions of each performance measure. FreeWaySim is designed to remove that duplication.

## 3. Methodology

Both models divide a freeway into $N$ cells (segments) $i = 1, \ldots, N$ of length $\Delta x_i$ with $\lambda_i$ lanes, advanced in discrete time steps $k$ of length $\Delta t$. Each cell may carry one on-ramp and one off-ramp. The state is the total density $\rho_i$ (vehicles per mile, vpm); METANET adds the mean speed $v_i$(mph). Inputs are the mainline demand at the upstream end, on-ramp demands $d_i$, off-ramp split ratios $\beta_i$ (or off-ramp flows), and the outflow capacity at the downstream end.

### 3.1 Cell Transmission Model

FreeWaySim implements the asymmetric CTM of CTMSIM (Kurzhanskiy, 2007). Each cell has a triangular fundamental diagram with capacity $F_i$, free-flow speed $v_i$, congestion wave speed $w_i$ and jam density $\bar{\rho}_i$; the critical density is $\rho c_i = F_i / v_i$. On-ramps have capacity $R_i$, storage for queue$q_i$, a blending factor $\gamma_i$ and an allocation factor $\xi_i$; off-ramps have capacity $S_i$ and split ratio$\beta_i$, with $\bar{\beta}_i = 1 - \beta_i$. The time step must satisfy the stability condition

$$\Delta t < \min_i \frac{\Delta x_i}{v_i} \tag{1}$$

On-ramp flows are limited by demand plus queue, by the space allotted in the cell, by ramp capacity and, when active, by the ramp controller C or queue controller Q:

$$r_i(k+1) = \min\left\{ d_i(k+1) + \frac{q_i(k)}{\Delta t},\ \xi_i \frac{\Delta x_i}{\Delta t}\left(\bar{\rho}_i - \rho_i(k)\right),\ R_i,\ \max\{C(r_i(k)), Q(r_i(k))\} \right\} \tag{2}$$

$$q_i(k+1) = \max\{q_i(k) + \left(d_i(k+1) - r_i(k+1)\right)\Delta t,\ 0\} \tag{3}$$

The flow from cell $i$ to cell $i+1$ is the least of the upstream sending flow, the downstream receiving flow, the flow the off-ramp capacity allows, and the cell capacity:

$$\begin{aligned} f_i(k+1) = \min\Bigg\{ & \bar{\beta}_i v_i \left(\rho_i(k) + \gamma_i r_i(k+1)\frac{\Delta t}{\Delta x_i}\right),\ w_{i+1}\Bigg(\bar{\rho}_{i+1} - \rho_{i+1}(k) \\ & - \gamma_{i+1} r_{i+1}(k+1)\frac{\Delta t}{\Delta x_{i+1}}\Bigg),\ \frac{\bar{\beta}_i}{\beta_i} S_i,\ F_i \Bigg\} \end{aligned} \tag{4}$$

For the last cell the receiving term is replaced by the downstream outflow capacity. Off-ramp flows and the density update follow:

$$s_i(k+1) = \frac{\beta_i}{\bar{\beta}_i} f_i(k+1) \quad (\beta_i < 1) \tag{5}$$

$$\rho_i(k+1) = \rho_i(k) + \frac{\Delta t}{\Delta x_i}\left(f_{i-1}(k+1) + r_i(k+1) - f_i(k+1) - s_i(k+1)\right) \tag{6}$$

The actual speed is the outflow divided by density, capped at free-flow speed:

$$V_i(k+1) = \min\left\{ v_i,\ \frac{f_i(k+1) + s_i(k+1)}{\rho_i(k+1)} \right\} \tag{7}$$

From these, FreeWaySim computes the measures CTMSIM reports: instantaneous travel time $TT = \Sigma \Delta x_i / V_i$; vehicle-hours traveled $VHT_i = (\rho_i \Delta x_i + q_i)\Delta t$; vehicle-miles traveled $VMT_i = \rho_i V_i \Delta x_i \Delta t$; delay, the VHT in excess of travel at free-flow speed; and productivity loss $PL_i = (1 - f_i/F_i)\Delta x_i \Delta t$ in congested cells (Kurzhanskiy, 2007). Incidents scale a cell's capacity by a user factor between two times while keeping $v_i$ and $w_i$. Four defects found in the MATLAB code are corrected, each documented and the first switchable for reproducibility: a controller-counter reversal, a zero wave speed for uncalibrated links in BackWave.m, profile periods computed from the unadjusted time step, and VHT and VMT double-counted on resume.

## 3.2 METANET

FreeWaySim's METANET follows Papageorgiou et al. (2010). Density obeys conservation, with $q_i = \rho_i v_i$ the flow leaving cell $i$ and $r_i$ the on-ramp flow entering it:

$$\rho_i(k+1) = \rho_i(k) + \frac{\Delta t}{\Delta x_i}\left(q_{\text{in},i}(k) + r_i(k) - q_i(k)\right) \tag{8}$$

Off-ramps follow the node equations: the off-ramp takes $\beta_i\ q_i$ and the rest, $q_{in,i+1} = (1 - \beta_i) q_i$, continues downstream. This is the convention of the CTM, so a split ratio means the same in both models. (The metanet-calibration code of Chan et al. (2026) instead writes the outflow as $q_i/(1 - \beta_i)$, which treats $\rho_i v_i$ as the continuing flow.) Mean speed evolves by relaxation, convection and anticipation, with the merging and lane-drop terms:

$$
\begin{aligned}
v_i(k+1) = {} & v_i + \frac{\Delta t}{\tau}[V(\rho_i) - v_i] + \frac{\Delta t}{\Delta x_i} v_i (v_{i-1} - v_i) - \frac{\nu \Delta t}{\tau \Delta x_i} \frac{\rho_{i+1}/\lambda_{i+1} - \rho_i/\lambda_i}{\rho_i/\lambda_i + \kappa} \\
& - \frac{\delta \Delta t \, r_i v_i}{\Delta x_i \lambda_i (\rho_i/\lambda_i + \kappa)} - \frac{\varphi \Delta t \, \Delta\lambda_i \, \rho_i v_i^2}{\Delta x_i \lambda_i^2 \rho_{cr,i}}
\end{aligned}
\tag{9}
$$

Here $\tau$ is the relaxation time, ν the anticipation coefficient, $\kappa$ a constant, $\delta$ and $\varphi$ the merging and lane-drop coefficients, and $\Delta\lambda_i = \lambda_i - \lambda_i + 1 > 0$ at a lane drop. The desired speed is the exponential speed–density relation, capped by a variable speed limit $v_{VSL}$ where one applies, with α a non-compliance factor:

$$
V(\rho_i) = \min\left\{ v_{f,i} \exp\left[ -\frac{1}{a_i} \left( \frac{\rho_i}{\lambda_i \rho_{cr,i}} \right)^{a_i} \right], \; (1+\alpha)\, v_{\text{VSL}} \right\} \tag{10}
$$

The upstream end and every on-ramp use the origin queue model (Papageorgiou et al., 2010). Demand that cannot enter waits in a queue w and is released when space allows:

$$
\begin{aligned}
q_o(k) = {} & \min\left\{ d_o(k) + \frac{w_o(k)}{\Delta t}, \; Q_o \min\left[ 1, \; \frac{\rho_{\max} - \rho_\mu/\lambda_\mu}{\rho_{\max} - \rho_{cr,\mu}} \right] \right\}, \qquad w_o(k+1) \\
& = w_o(k) + \Delta t \left( d_o(k) - q_o(k) \right)
\end{aligned}
\tag{11}
$$

where μ is the receiving cell and $Q_o$ the ramp capacity, or the first cell's capacity for the mainline origin. Ramp controllers set an upper limit on $q_o$, as in the CTM. At the downstream end, an outflow capacity below the last cell's capacity is converted to the congested-branch density at which $\lambda\rho V(\rho)$ equals it; otherwise the downstream density equals the last cell's (free outflow). Speeds are floored at v_min and densities capped at $\lambda\rho_{max}$.

**Shared fundamental diagram.** By default METANET takes each cell's free-flow speed and capacity from its CTM diagram and sets the critical density so that the capacities match:

$$
\rho_{cr,i} = \frac{F_i}{\lambda_i v_{f,i}} \, e^{1/a_i}, \qquad \text{so that} \quad \lambda_i v_{f,i} \, \rho_{cr,i} \, e^{-1/a_i} = F_i \tag{12}
$$

Both models then describe the same road; **Figure 3** shows the two diagrams for the study corridor. METANET's critical density exceeds the CTM's, because the exponential curve peaks later, so each model's own critical density is used to classify congestion. Explicit values of $v_f$ and $\rho_{cr}$, per cell if needed, can be entered instead, including calibrated sets saved by the metanet-calibration code (Chan et al., 2026).

**Time step.** METANET needs $\Delta t \leq \Delta x_i / v_{f,i}$ and $\Delta t \leq \tau$. FreeWaySim picks the largest step meeting both that divides the demand-profile interval evenly.

**Table 3.** METANET parameters in FreeWaySim, entered in metric units and converted internally.

| Parameter | Symbol | Default | Unit | Range used by Chan et al. (2026) |
| --- | --- | --- | --- | --- |
| Relaxation time | $\tau$ | 18 | s | 15–60 |

| Parameter | Symbol | Default | Unit | Range used by Chan et al. (2026) |
|---|---|---|---|---|
| Anticipation coefficient | $\nu$ | 60 | $km^2/h$ | 15–60 |
| Anticipation constant | $\kappa$ | 40 | veh/km/lane | 5–60 |
| Speed–density exponent | $a$ | 1.867 | – | 0.5–5 |
| Merging coefficient | $\delta$ | 0.0122 | – | – |
| Lane-drop coefficient | $\varphi$ | 0 (off) | – | – |
| Maximum density | $\rho_{max}$ | 180 | veh/km/lane | – |
| Minimum speed | $v_{min}$ | 7 | km/h | – |
| VSL non-compliance | $\alpha$ | 0 | – | – |

The defaults are starting values, not calibrated constants; Section 3.3 describes how they can be calibrated against field data.

## 3.3 Development of FreeWaySim

FreeWaySim is written in Python 3 with NumPy and Matplotlib, uses SciPy for calibration and the LQI controller, and has a Tkinter interface that runs from Python's standard IDLE editor. It reads and writes CTMSIM's MATLAB configuration files as well as its own JSON format. Results export to CSV and to a MATLAB structure that CTMSIM's plotting scripts read unchanged.

**Architecture.** **Figure 1** shows the design: everything except the model core is shared. At every time step the engine reads the demand, split-ratio and off-ramp-flow profiles, applies active incidents and speed limits, and sets on-ramp flows from the ramp controllers or the model's own supply (Eq. 2 or 11). It then calls the CTM or METANET core and records the new state. Exact vehicle accounting tracks every vehicle entering, leaving and stored, so conservation can be checked to rounding error.

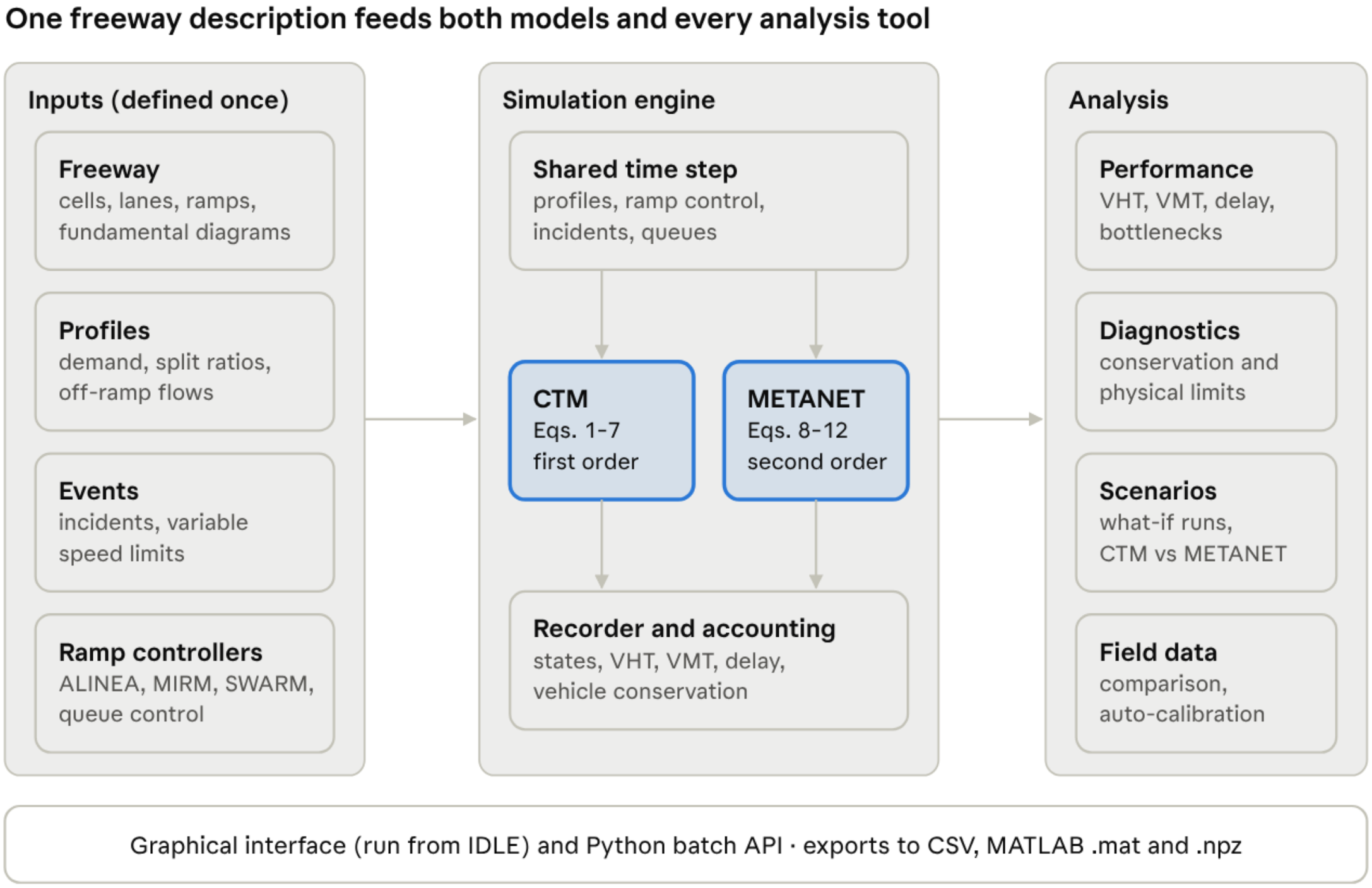

**Figure 1.** FreeWaySim architecture: inputs, shared engine with two model cores, analysis

**Shared inputs, model-specific physics.** Incidents scale capacity in the CTM; in METANET they close the matching share of lanes, so per-lane density and speed respond. Ramp controllers (ALINEA, CP, IRM, MIRM, LQI, SWARM and two queue controllers, ported from CTMSIM) query the active model's critical density and capacity, so each runs unchanged with either model. Users can add controllers in a plug-in file.

**Interface.** The main window plots flow, density or speed along the corridor, colours a road strip by traffic state, and tracks travel time while the simulation runs (**Figure 2**). Editors cover the freeway layout, fundamental diagrams, profiles, ramps, controllers, incidents, speed limits and METANET parameters; the last shows the two models' diagrams side by side for any cell. An analysis window gathers the performance report, diagnostics, scenario comparison, field-data comparison and verification benchmarks.

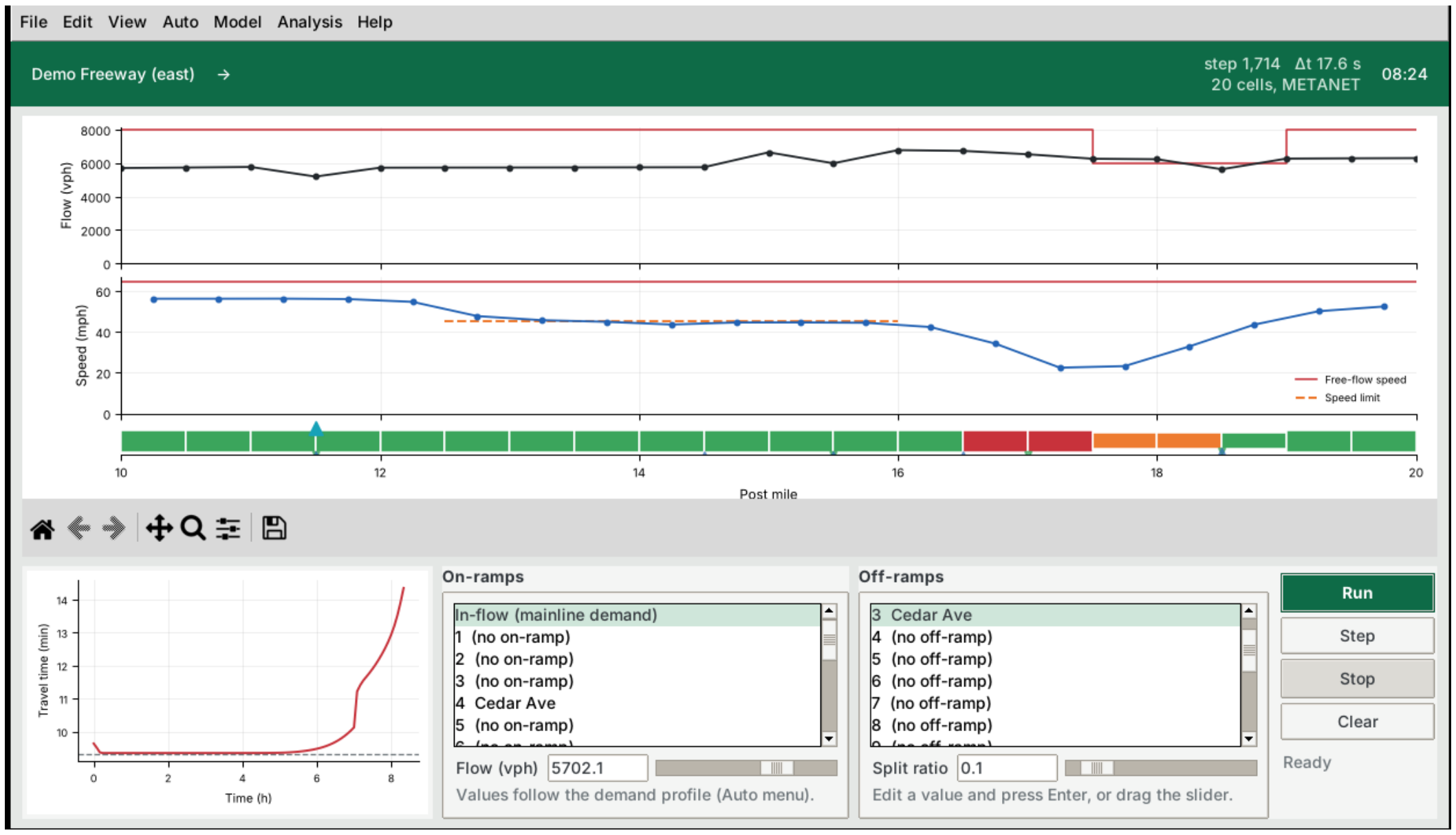

**Figure 2.** FreeWaySim main window during a METANET run with a 45 mph variable speed limit (dashed orange) on cells 6–12, at 08:24.

**Analysis facilities.** The performance report computes VMT, VHT, delay, productivity loss and travel times, and ranks active bottlenecks: boundaries where the upstream cell is congested and the downstream cell is not. Diagnostics check vehicle conservation, physical limits, the Courant number and boundary effects. Field-data comparison reports RMSE, MAE, bias, $R^2$, MAPE, the share of GEH values below 5 and congestion agreement. Automatic METANET calibration applies the output-error method of Papageorgiou et al. (2010), minimizing squared speed or flow errors over bounded parameters with SciPy's trust-region least squares.

**Verification.** Three checks establish that the code solves the intended equations:

1. **CTM against MATLAB.** The original CTMSIM functions, run in GNU Octave 8.4, and FreeWaySim agree to a relative difference of $3–5 \times 10^{-16}$ in seven scenarios. These cover demand profiles, controllers with queue control, legacy controller timing, split-ratio and off-ramp-flow profiles, manual flows and the calibrated speed model.
2. **METANET against an independent implementation.** On a 12-segment freeway with a 3→2→3 lane drop and a congestion wave spilling back from downstream, FreeWaySim matches the metanet-calibration code of Chan et al. (2026). The worst relative differences over 3 hours at 10-s steps are $1.0 \times 10^{-15}$ in density and $8.5 \times 10^{-16}$ in speed.
3. **Benchmarks against theory.** Twelve small freeways with known answers give 30 checks, all of which pass (**Table 4**).

**Table 4.** Verification benchmarks: expected values from traffic-flow theory against FreeWaySim.

| Model | Benchmark | Measure | Expected | FreeWaySim |
| --- | --- | --- | --- | --- |
| CTM | Free-flow steady state, 5,000 vph | Density; speed | 77.5 vpm; 64.52 mph | 77.5; 64.52 |

| Model | Benchmark | Measure | Expected | FreeWaySim |
|---|---|---|---|---|
| | Lane drop 4→3 lanes | Discharge; queue density; queue-tail speed | 6,000 vph; 253 vpm; −6.92 mph | 6,000; 253; −6.923 |
| | On-ramp demand above capacity | Queue after 1 h | 300 veh | 300.4 |
| | Off-ramp, split ratio 0.2 | Off-ramp flow | 1,000 vph | 1,000 |
| | Incident, half capacity | Discharge during; after clearance | 4,000; 8,000 vph | 4,000; 8,000 |
| | Full day, demo corridor | Vehicle imbalance (103,827 entered) | 0 veh | $6.9 \times 10^{-10}$ |
| METANET | Free-flow steady state, 5,000 vph | Density; speed | 85.52 vpm; 58.47 mph | 85.52; 58.47 |
| | On-ramp demand above capacity | Queue after 1 h | 300 veh | 300.4 |
| | Off-ramp, split ratio 0.2 | Off-ramp flow | 1,000 vph | 1,000 |
| | 40 mph limit on 16 cells | Speed inside the zone | 40 mph | 40.004 |
| | Lane drop 4→3 lanes | Discharge, up to 12% below capacity accepted | 6,000 vph | 5,969 |
| | Full day with metering, incident and limit | Vehicle imbalance | 0 veh | $3.3 \times 10^{-10}$ |

The calibration routine was tested on synthetic speeds from a METANET run with hidden parameters plus 2 mph noise. Over 12 hours of data it recovered the free-flow speed (98.2 against 98 km/h), critical density (36.3 against 36 veh/km/lane) and exponent (2.16 against 2.2). The anticipation parameters $\nu$ and $\kappa$ came within about 10%, and the speed RMSE fell from 7.74 to 2.00 mph, the noise level, after 78 simulations (48 s).

# 4. Numerical Simulation

## 4.1 Hypothetical corridor

The test bed is a hypothetical 10-mile (16.1-km) one-directional freeway with a lane drop, five on-ramps and four off-ramps (**Figure 3a**, **Table 5**). It is long enough for queues from the lane drop to grow over several miles, and its ramps create merge and diverge interactions on both sides of the bottleneck. Both models read the identical description, demand and settings; only the traffic model changes.

**Table 5.** Corridor and simulation settings.

| **Item** | **Value** |
| --- | --- |
| Extent | Post mile (PM) 10.0 to 20.0, 20 cells of 0.5 mi |
| Lanes | 4, except 3 on cells 16–18 (PM 17.5–19.0) |
| Fundamental diagram (CTM) | 2,000 vph per lane capacity, 64.5 mph free-flow speed, 31 vpm per lane critical density, 160 vpm per lane jam density, 15.5 mph wave speed |
| Fundamental diagram (METANET) | Same free-flow speed and capacity (Eq. 12), $a = 1.867$, critical density 53 vpm per lane (33 veh/km/lane) |
| On-ramps | Cedar Ave (cell 4), Maple Ave (10), Oak St (12), Pine Blvd (14), Elm Rd (18); 1,500 vph capacity, 100 vehicles storage |
| Off-ramps | Cedar Ave (cell 3), Oak St (11), Pine Blvd (14), Elm Rd (17); split ratio 0.1, 1,500 vph capacity |
| Demand | 24-h profile at 5-min resolution. Mainline 1,050–5,833 vph (peak 08:00). On-ramps peak at 17:25 with 550–917 vph. Daily total 103,828 vehicles (67,588 mainline, 36,240 on-ramp) |
| Downstream boundary | 8,000 vph outflow capacity (no downstream restriction) |
| Time step | CTM 25 s (stability limit 27.9 s); METANET 17.65 s ($\leq \tau = 18$ s and dividing 5 min) |
| Recording | Every 5 min |

Five scenario groups are simulated. S0 has no control. S1 meters every on-ramp with ALINEA plus a queue-override controller that releases vehicles when a queue exceeds storage. S2 adds an incident that halves the capacity of cell 13 (PM 16.0–16.5) from 16:00 to 16:45. S3 (METANET only) imposes a 50 or 45 mph speed limit on cells 9–15 (PM 14.0–17.5) from 06:30 to 09:30, upstream of the lane drop. S4 varies METANET's parameters one at a time to gauge sensitivity.

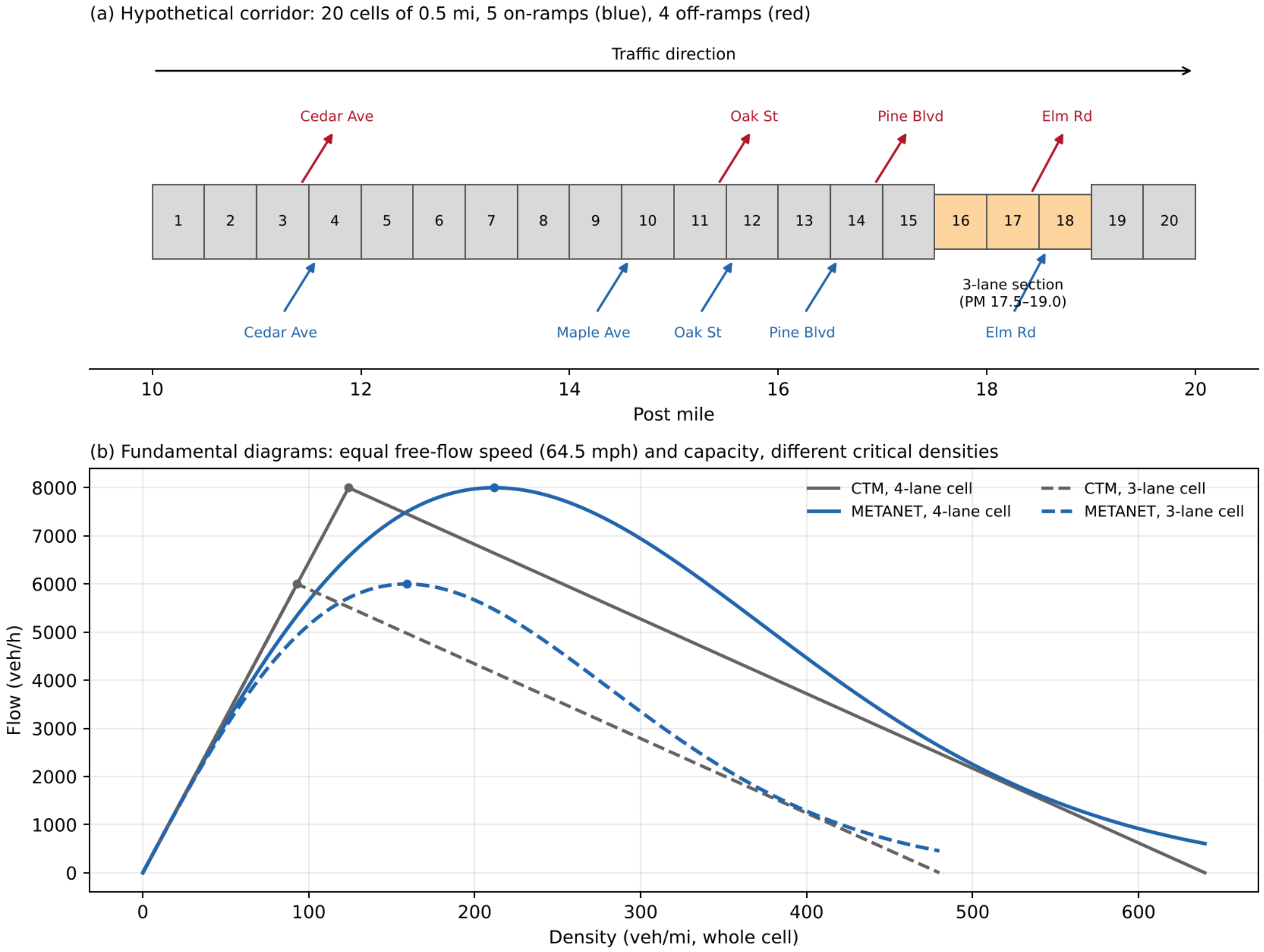

**Figure 3.** (a) Layout of the hypothetical corridor. (b) Fundamental diagrams of a 4-lane and a 3-lane cell under the two models: equal free-flow speed and capacity, different critical densities.

## 4.2 CTM results

Without control (S0), the CTM produces recurrent congestion in both peaks, triggered at the lane drop and the Elm Rd merge (**Figure 4a**). Speeds fell below 40 mph from 07:40 to 09:35 and from 16:50 to 19:20, and the evening queue reached back to PM 11.5, six miles upstream of the lane drop. The minimum speed was 14.3 mph. Peak travel time was 22.2 min at 18:15, against a free-flow time of 9.3 min.

Bottleneck detection found three active boundaries: the lane drop at PM 17.5 (from 07:40), the Elm Rd merge into the 3-lane section at PM 19.0, and PM 18.0 between them. Each discharged exactly 6,000 vph, 100% of capacity, as first-order theory prescribes for a CTM without capacity drop.

**Table 6.** CTM results by scenario (24 h).

| Scenario | VHT (veh·h) | Delay (veh·h) | Mean speed (mph) | Peak travel time (min) | Congested cell-hours | Ramp queueing (veh·h) | Demand turned away (veh) |
| --- | --- | --- | --- | --- | --- | --- | --- |
| S0 No control | 13,683 | 2,712 | 51.7 | 22.2 | 36.7 | 0 | 0 |

| Scenario | VHT (veh·h) | Delay (veh·h) | Mean speed (mph) | Peak travel time (min) | Congested cell-hours | Ramp queueing (veh·h) | Demand turned away (veh) |
|---|---|---|---|---|---|---|---|
| S1 ALINEA + queue override | 13,600 | 2,648 | 55.8 | 17.7 | 22.8 | 934 | 0 |
| S2 Incident | 16,170 | 5,316 | 43.3 | 39.7 | 57.1 | 0 | 1,087 |

Ramp metering (S1) cut productivity loss from 4.75 to 3.10 lane-mi-h (35%), congested cell-hours by 38% and peak travel time by 20%. Total delay fell only 2.4%, because 934 veh·h of waiting moved onto the ramps. Ramp queues peaked at 112 vehicles, 12% above storage, which the queue override then limited.

The incident (S2) nearly doubled delay to 5,316 veh·h and raised peak travel time to 39.7 min. During the incident the CTM held discharge to 4,000 vph, as its capacity constraint requires. The queue then reached the upstream boundary, and 1,087 vehicles could not enter. Their waiting time is not in VHT, so S2's delay is a lower bound, and the run diagnostics flag the corridor as too short for this event.

## 4.3 METANET results

Under the same demand, METANET congests later, shallower and over a shorter stretch (**Figure 4b**). Speeds fell below 40 mph from 07:55 to 09:15 and from 17:00 to 18:55. The evening queue reached PM 15.0, 2.5 miles upstream of the lane drop, with a minimum speed of 16.3 mph. Peak travel time was 16.4 min at 18:10.

The main active bottleneck sat at the Elm Rd merge (boundary PM 18.5) for 3.3 h. It discharged 5,659 vph on average, 94.3% of capacity: a capacity drop of about 6% emerging from the speed dynamics without being specified. Away from the queues, speeds also fell gradually with density on the exponential curve; at 5,000 vph a 4-lane section runs at 58.5 mph rather than 64.5 mph. This produces the broad lighter bands across the whole corridor in each peak.

**Table 7.** METANET results by scenario (24 h).

| Scenario | VHT (veh·h) | Delay (veh·h) | Mean speed (mph) | Peak travel time (min) | Congested cell-hours | Ramp queueing (veh·h) | Demand turned away (veh) |
|---|---|---|---|---|---|---|---|
| S0 No control | 13,287 | 2,130 | 54.2 | 16.4 | 12.9 | 0 | 0 |
| S1 ALINEA + queue override | 13,280 | 2,120 | 54.9 | 15.3 | 11.3 | 153 | 0 |
| S2 Incident | 13,840 | 2,681 | 52.0 | 19.0 | 17.9 | 0 | 0 |
| S3 Speed limit 50 mph | 13,420 | 2,258 | 53.7 | 16.4 | 13.3 | 0 | 0 |

| Scenario | VHT (veh·h) | Delay (veh·h) | Mean speed (mph) | Peak travel time (min) | Congested cell-hours | Ramp queueing (veh·h) | Demand turned away (veh) |
|---|---|---|---|---|---|---|---|
| S3 Speed limit 45 mph | 13,580 | 2,428 | 53.0 | 16.4 | 13.9 | 0 | 0 |

Ramp metering (S1) cut productivity loss by 38% and peak travel time by 6%, at a cost of 153 veh·h of ramp queueing; delay fell 0.5%. The incident (S2) added 26% to delay. Through the incident cell, however, METANET discharged about 5,400 vph, well above the 4,000 vph equilibrium capacity of the two remaining lanes. The lighter density downstream drives the anticipation term in Eq. 9 strongly positive, and with convection it kept speeds near 29 mph instead of the 12 mph equilibrium value. Representing an incident only as a lane closure therefore understates its effect in METANET; dedicated incident formulations exist for this purpose (Sanwal et al., 1996; Huang et al., 2025).

The fixed speed limits (S3) did not help: delay rose 6% at 50 mph and 14% at 45 mph, while evening travel times, outside the limit's hours, were unchanged. The reductions of 47–49% in total time spent reported for the Amsterdam A10 came from optimized, coordinated speed limits (Papageorgiou et al., 2010; Carlson et al., 2010b). A fixed schedule like this test does not attempt that.

**Table 8.** Sensitivity of METANET results to its parameters (S0 demand; one parameter changed at a time from **Table 3**).

| Variant | Time step (s) | Delay (veh·h) | Change in delay | Peak travel time (min) | Congested cell-hours |
|---|---|---|---|---|---|
| Defaults | 17.65 | 2,130 | – | 16.4 | 12.9 |
| $\nu = 30$ $km^2/h$ | 17.65 | 5,174 | +143% | 38.2 | 25.9 |
| $\nu = 90$ $km^2/h$ | 17.65 | 1,422 | −33% | 12.8 | 5.2 |
| $\tau = 12$ s | 12.00 | 1,847 | −13% | 15.0 | 10.6 |
| $\tau = 24$ s | 23.08 | 1,256 | −41% | 30.7 | 8.9 |
| $a = 1.4$ | 17.65 | 2,310 | +8% | 14.2 | 4.3 |
| $a = 2.5$ | 17.65 | 3,703 | +74% | 34.8 | 30.1 |
| $\delta = 0$ | 17.65 | 2,128 | −0.1% | 16.4 | 12.9 |

Within plausible ranges, delay varied from 1,256 to 5,174 veh·h, −41% to +143% of the default, with $\nu$ and $a$ the most influential parameters. The merging coefficient $\delta$ hardly mattered on this corridor. Congested cell-hours are not comparable across values of $a$, because Eq. 12 moves the critical density with $a$.

The $\tau = 24$ s run shows a further hazard. Its delay fell, yet its peak travel time nearly doubled, because speeds in nearly empty cells (1–8 vpm) dropped to the 4.3 mph floor. Those cells carried almost no vehicles, so VHT barely changed, but the instantaneous travel time $\Sigma \Delta x/V$ did. This is the unrealistic-speed behaviour that motivated Bounded-METANET (Zhao et al., 2025), and it means travel-time results from an uncalibrated METANET need checking cell by cell.

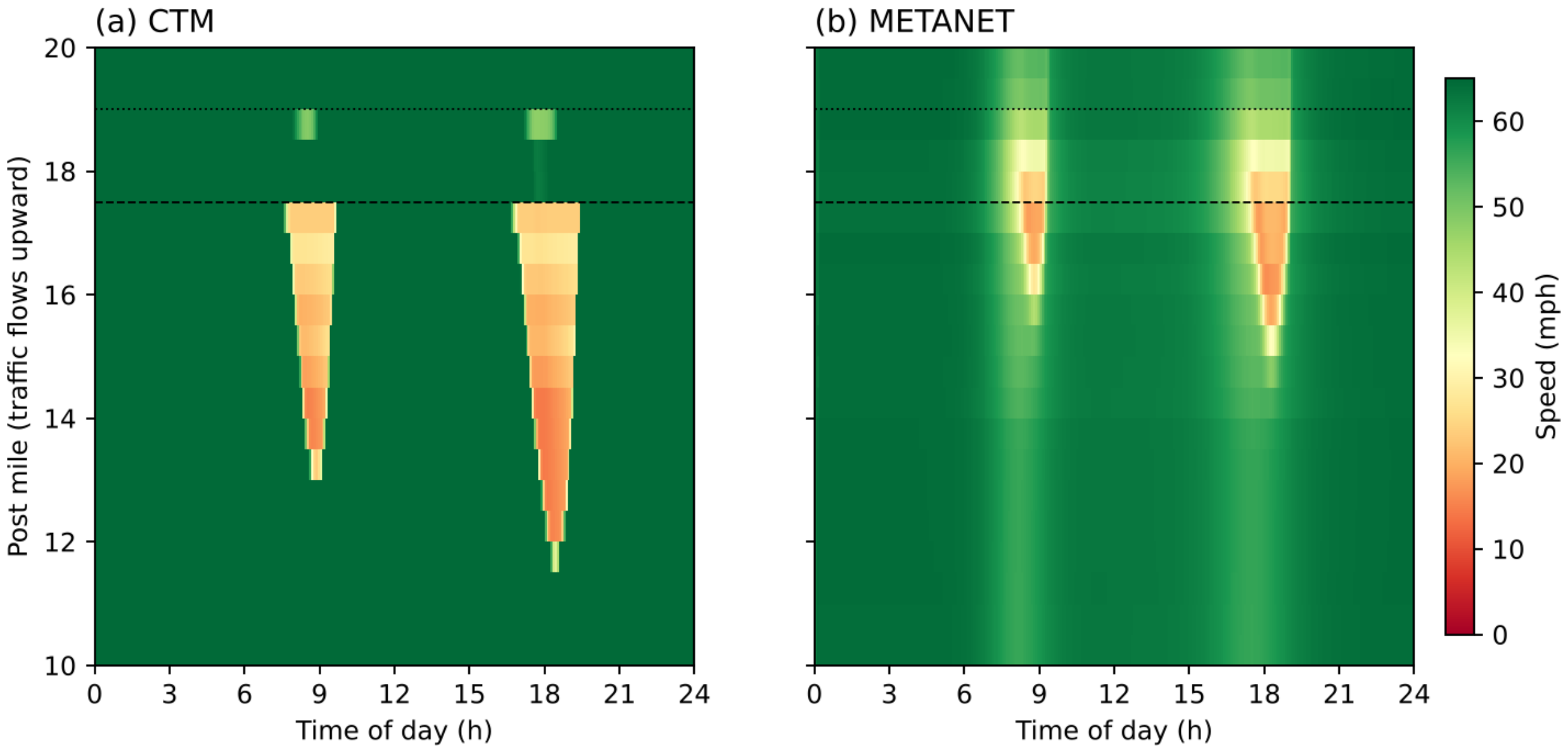

**Figure 4.** Speed contours for S0, the uncontrolled base case: (a) CTM; (b) METANET. Dashed line: lane drop at PM 17.5; dotted line: end of the 3-lane section at PM 19.0.

## 5. Result Comparison

Under identical inputs, METANET predicted 21% less delay than the CTM (2,130 against 2,712 veh·h) and a 26% lower evening peak travel time. Its congestion began later, ended earlier and reached 3.5 miles less far upstream (**Figure 5**, **Table 9**).

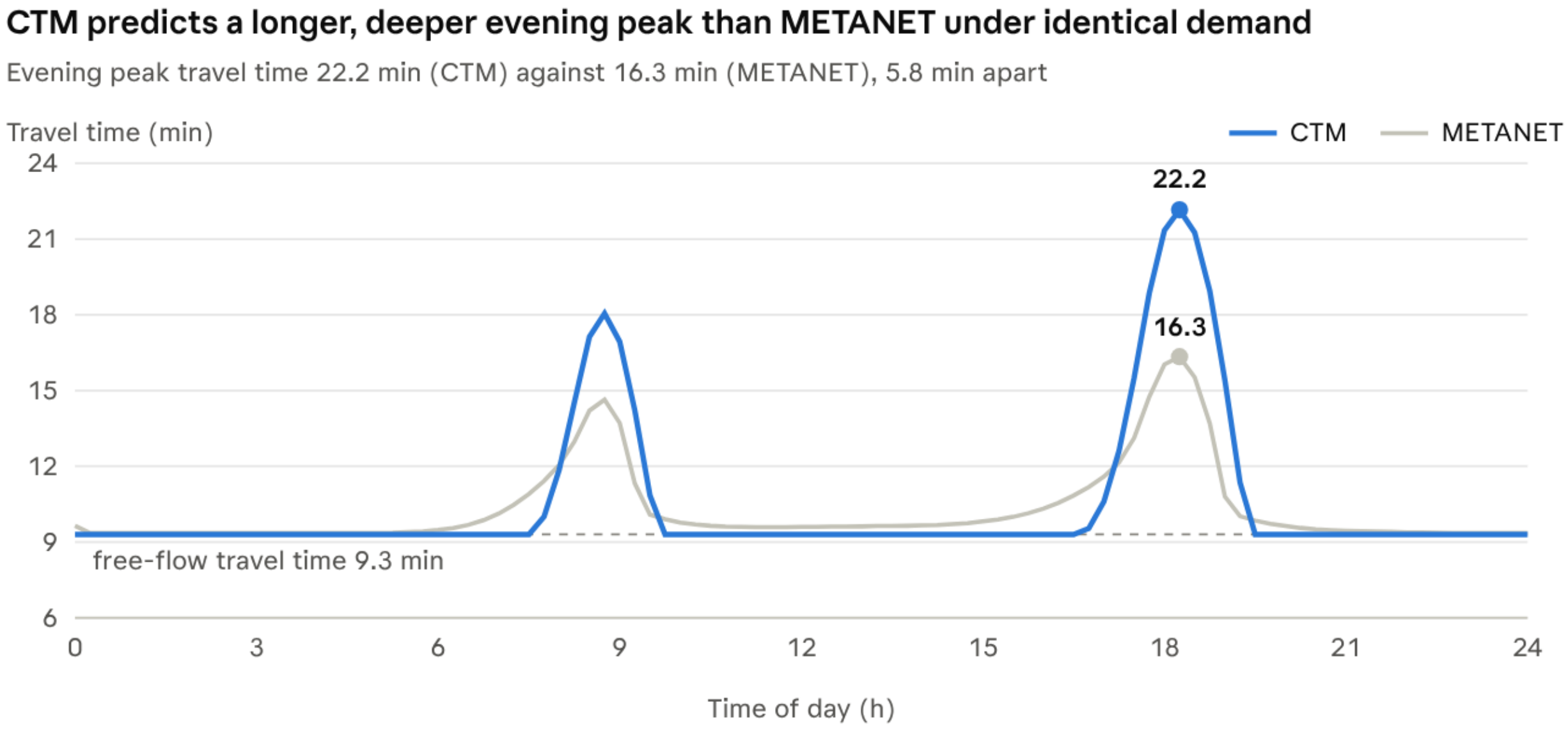

**Figure 5.** Instantaneous travel time over PM 10–20, scenario S0, sampled every 15 min from FreeWaySim runs

**Figure 5** also shows METANET running slightly slower than free flow outside the peaks, by about 0.3 min at midday, because its exponential speed–density curve lowers speed at moderate densities. The CTM keeps the free-flow speed up to its critical density.

**Table 9.** Characteristics of the two models' results on the same corridor.

| Characteristic | CTM | METANET |
| --- | --- | --- |
| Speed below 40 mph, morning | 07:40–09:35 | 07:55–09:15 |
| Speed below 40 mph, evening | 16:50–19:20 | 17:00–18:55 |
| Furthest upstream reach of the evening queue | PM 11.5 | PM 15.0 |
| Active bottlenecks | PM 17.5 (lane drop), 18.0, 19.0 (Elm Rd merge) | PM 18.5 (Elm Rd merge); PM 18.0 briefly |
| Queue discharge as a share of capacity | 100% | 94.3% |
| Speed at 5,000 vph on four lanes | 64.5 mph | 58.5 mph |
| Ramp metering: change in delay; in peak travel time | −2.4%; −20% | −0.5%; −6% |
| Incident: change in delay | +96% (lower bound) | +26% |
| Discharge through the incident cell (capacity 4,000 vph) | about 4,000 vph | about 5,400 vph |
| Time step; steps per day; run time for 24 h | 25 s; 3,456; 0.82 s | 17.65 s; 4,896; 1.29 s |

**Why the models differ.** Three mechanisms explain the gap:

1. **Shape of the fundamental diagram.** With equal free-flow speed and capacity, METANET's critical density is 53 vpm per lane against the CTM's 31 (**Figure 3b**). Traffic can therefore grow denser before it is classed as congested and before speeds collapse.
2. **Speed dynamics.** Relaxation, convection and anticipation spread each transition over several cells and minutes. Queues build and dissolve more gradually than in the CTM, whose speeds follow density instantly.
3. **Where capacity is lost.** In METANET the binding bottleneck is the Elm Rd merge, where a capacity drop of about 6% emerges from the dynamics. The CTM activates the lane drop first and discharges every bottleneck at exactly its capacity, as a first-order model without capacity drop must (Kontorinaki et al., 2017).

**Strategy evaluation.** The models agreed on the direction of every effect: metering cut productivity loss and peak travel time, and the incident raised delay. They disagreed on magnitudes by a factor of three to four. Part of the incident gap comes from representation rather than physics: METANET's lane closure did not cap the cell's outflow (Section 4.3). In both models metering mainly moved waiting from the freeway to the ramps, so total delay changed by less than 3%.

**Calibration matters more than model choice.** Changing one METANET parameter within plausible bounds moved delay from −41% to +143% of the default (**Table 8**). That range contains the −21% gap between the two models. This agrees with Papageorgiou et al. (2010) that results depend most on the fundamental-diagram parameters, and with Hickert et al. (2026) on the sensitivity of calibrated METANET models. Neither model's figures should guide a decision before calibration against field data, which FreeWaySim supports directly.

**Accounting and cost.** Both models moved the same traffic: throughput, the sum of flow times cell length, agreed to 0.003% (700,792 against 700,774 veh·mi), and both conserved vehicles to about $10^{-9}$. Reported VMT differed by 1.7% only because CTMSIM's definition caps each cell's speed at free flow (Eq. 7). Both models simulated a day in about a second; METANET needed 42% more steps because its time step may not exceed $\tau$.

In practice, the CTM suits screening studies where bottleneck location, queue extent and capacity are the main questions, because it has few parameters. METANET suits studies where speeds, capacity drop or speed limits matter, provided it is calibrated. When a decision depends on the size of a benefit, running both on one description, as FreeWaySim allows, shows how much the answer depends on the model.

## 6. Conclusion

FreeWaySim was developed as a Python tool in which one freeway description can be run using either the first-order CTM or the second-order METANET model. The two models share the same inputs, ramp controllers, incidents, performance measures and analysis tools. Each model was independently verified. The CTM reproduces the CTMSIM to $3 - 5 \times 10^{-16}$ unit precision, METANET matches an independent Python implementation to about $10^{-15}$ and all 30 of the benchmarks checks against traffic flow theory pass.

On a hypothetical 10 mile corridor the two models produced very different results from the same inputs. METANET predicted 21% less delay, 26% lower evening peak travel times and queues extending 3.5 miles less upstream. It also produced a capacity drop of around 6% at the binding merge which the CTM by construction cannot. The models agreed on the direction of the effect of every strategy but the magnitudes were different by a factor of 3 to 4.

Two things are of critical importance for practice. Firstly, the METANET results moved from -41% to +143% of their default delay as the single parameters were varied within reasonable ranges. That range is greater than the difference between the models so calibration against field data is of much greater importance than the model choice. Secondly, the way an event is represented can have a massive effect on its estimated impact. A lane closure event for instance resulted in METANET discharging 36% more than the reduced capacity. Running both models on the same description will show these dependencies before any decision is made.

**Limitations.** The corridor is hypothetical, so neither model's accuracy against real traffic was assessed here. FreeWaySim handles a single freeway with ramps; it does not yet model networks, junctions or route choice (destination-oriented METANET). METANET's default parameters are uncalibrated starting values. The speed-limit scheme tested was fixed rather than optimized, and METANET speeds can still leave the physical range, as the $\tau = 24$ s run showed.

**Future work.** Planned extensions follow the gaps identified above:

- Calibrate and validate both models on field corridors, including non-lane-based heterogeneous traffic of the kind studied by Kays et al. (2015) and Hossain et al. (2016).
- Add Bounded-METANET (Zhao et al., 2025) and first-order models with capacity drop (Kontorinaki et al., 2017).
- Add a dedicated incident formulation (Sanwal et al., 1996; Huang et al., 2025) and time-varying calibration (Hickert et al., 2026).
- Extend the tool to networks with junctions (Daganzo, 1995a; Papageorgiou et al., 2010) and to optimized ramp metering and speed-limit control.